%% file: main.tex
\documentclass[conference]{IEEEtran}
\IEEEoverridecommandlockouts
\usepackage{amsmath,amssymb,amsfonts,graphicx,hyperref}
\hypersetup{hidelinks}
\usepackage{cite,textcomp,xcolor,tikz,pgfplots}
\usepackage[nolist]{acronym}
\usepgfplotslibrary{groupplots}
\usetikzlibrary{shapes,arrows,arrows.meta,calc,positioning,fit}
\pgfplotsset{compat=1.18}
\tikzset{>=latex}
\DeclareRobustCommand{\linestyleicon}[1]{\tikz[baseline=-0.5ex,x=1em]{\draw[black,line width=0.65pt,line cap=round,#1] (0,0)--(1.8,0);}}

\renewcommand{\vec}[1]{\mathbf{#1}}
\newcommand{\vecs}[1]{\boldsymbol{#1}}
\newcommand{\mv}{\vec{m}}
\newcommand{\nv}{\vec{n}}
\newcommand{\xv}{\vec{x}}
\newcommand{\yv}{\vec{y}}
\newcommand{\muv}{\vecs{\mu}}
\newcommand{\Hm}{\vec{H}}
\newcommand{\Id}{\vec{I}}
\newcommand{\Vm}{\vec{V}}
\newcommand{\Lambdam}{\vecs{\Lambda}}
\newcommand{\Sigmam}{\vecs{\Sigma}}
\newcommand{\Nc}{{\cal N}}
\begin{acronym}
\acro{CSI}{channel state information}
\acro{NBP}{neural belief propagation}
\acro{BP}{belief propagation}
\acro{SNR}{signal-to-noise ratio}
\acro{MIMO}{multiple-input multiple-output}
\acro{QAM}{quadrature amplitude modulation}
\acro{GNN}{graph neural network}
\acro{EP}{expectation propagation}
\acro{SPA}{sum-product algorithm}
\acro{LE}{linear estimator}
\acro{NLE}{non-linear estimator}
\acro{i.i.d.}{independent and identically
distributed}
\end{acronym}
\definecolor{mittelblau}{RGB}{0, 126, 198}
\definecolor{rot}{RGB}{238, 28, 35}
\definecolor{apfelgruen}{RGB}{140, 198, 62}
\definecolor{mittelgrau}{RGB}{128, 128, 128}
\begin{document}

\title{Expectation Propagation with\\ Neural Belief Propagation  for MIMO Detection}

\author{\IEEEauthorblockN{Jannis Clausius\IEEEauthorrefmark{1}  \qquad Stephan ten Brink\IEEEauthorrefmark{1}} \thanks{This work is supported in part from the German Federal Ministry of Research, Technology and Space (BMFTR) within the project Open6GHubPlus/FKZ (16KIS2406).}

	\IEEEauthorblockA{
		\IEEEauthorrefmark{1} Institute of Telecommunications, Pfaffenwaldring 47, University of  Stuttgart, 70569 Stuttgart, Germany \\
		\\Email: clausius@inue.uni-stuttgart.de\\
	}
}

\maketitle

\begin{abstract}
Conventional expectation propagation (EP) detectors discard symbol dependencies when forming the input to the nonlinear estimator. We develop pairwise nonlinear estimators that retain selected dependence information from the linear estimator by passing additional messages to the nonlinear estimator. {This targets larger MIMO systems and higher-order constellations, where exploiting symbol dependencies may be particularly beneficial.}
 In particular, we derive pairwise factors from bivariate Gaussian cavity distributions, while a heuristic variant combines scalar cavity information with off-diagonal precision entries.
  Neural belief propagation processes the resulting factor graphs, and graph pruning controls computational complexity. For a $32\times32$ MIMO system with 16-QAM, the bivariate Gaussian cavity construction reduces the symbol error rate after one EP iteration and {improves detection within the evaluated iteration budgets} compared to other learned baselines. 
  {Pruning removes around $84\%$ of the candidate edges, ensuring that the computational complexity remains manageable.}

\end{abstract}
\acresetall

\section{Introduction}
Expectation propagation (EP) provides an iterative approach to \ac{MIMO} detection by alternating between a linear estimator (LE), which incorporates the observation model, and a nonlinear estimator (NLE), which incorporates the discrete symbol prior \cite{minka_expectation_2013,ep_senst,ep_cespedes}. Conventional EP supplies the NLE with independent scalar Gaussian cavity factors, discarding dependencies present in the joint LE output. Retaining selected dependencies offers an opportunity to improve detection, but requires a consistent construction of the cavity information and the nonlinear inference model. {This approach is particularly motivated by larger MIMO systems and higher-order constellations, where exploiting intersymbol dependencies may provide greater benefits than scalar demapping alone.}

\suppressfloats[t] 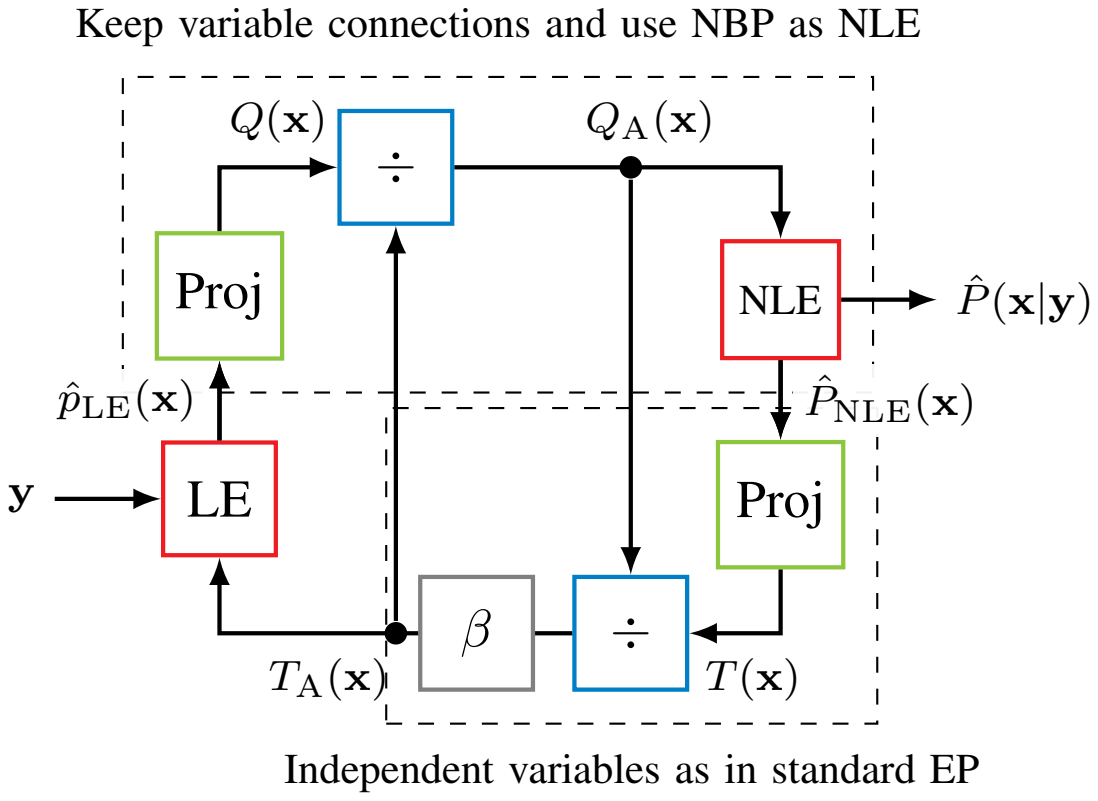
\begin{figure}[t]
    \centering
    \tikzstyle{block} = [draw,  thick, regular polygon, regular polygon sides=4, minimum width = 3em, inner sep=0pt]
    \tikzstyle{rblock} = [draw,  thick, rectangle, minimum width=3em,  minimum height=1.5em, inner sep=4pt]
    \tikzstyle{arrow} = [-latex, thick]
    \begin{tikzpicture}
        \node[block, draw=rot](F){\normalsize LE};
        \node[left =2em of F](F_in){\footnotesize $\yv$};
        \node[block, above =1.5em of F, draw=apfelgruen](marg){\normalsize Proj};
        
        \node[block, above right=0.1em and 1.0em of marg, draw=mittelblau](cav1){$\div$};
        
        \node[block, below right=0.25em and 5.0em of cav1, align=left, draw=rot](det){\footnotesize NLE};
        \node[right =1.8em of det](det_out){\footnotesize $\hat{P}(\xv|\yv)$};
        \node[block, below=1.5em of det , draw=apfelgruen](proj){\normalsize Proj};
        
        \node[block, below left=0.1em and 0.5em of proj, draw=mittelblau](cav2){$\div$};
        
        \node[fill,circle, anchor=center, inner sep=0.15em] at (cav1-|cav2) (c1){};
        \node[fill,circle, anchor=center, inner sep=0.15em] at (cav2-|cav1) (c2){};

        \draw[arrow] (F_in) -- (F);
        \draw[arrow] (F) -- (marg);
        \draw[arrow] (marg) |-node[above=0.1em, pos=0.75]{\footnotesize $Q(\xv)$} (cav1);
        \draw[arrow] (cav1) -|node[above=0.1em, pos=0.3]{\footnotesize $ Q_{\mathrm{A}}(\xv)$} (det);
        \draw[arrow] (det) -- (proj);
        \draw[arrow] (proj) |- node[below=0.1em, pos=0.65]{\footnotesize $ T(\xv)$} (cav2);
        \draw[arrow] (cav2) -|node[below=0.1em, pos=0.345]{\footnotesize $T_{\mathrm{A}}(\xv)$} (F);
        \draw[arrow] (c1) -- (cav2);
        \draw[arrow] (c2) -- (cav1);
         \draw[arrow ] (det) -- (det_out);
        \node[block, left=0.7em  of cav2,draw=mittelgrau, fill=white](momentum){$\beta$};

        \node[ below left=2.75em and 0.2em of F](l_u){};
        \node[ above left=9em and 0.2em of F](l_o){};

        \node[  right=0em and 13.2em of l_u](r_u){};
        \node[  right=0em and 13.2em of l_o](r_o){};

        \node[draw, dashed, rectangle, fill=none, fit=(marg)(cav1)(det), inner sep=0.6em] (pairwise_chain) {};
        \node[above=0.2em of pairwise_chain.north, align=center, font=\footnotesize, text width=0.85\columnwidth] {Keep variable connections and use NBP as NLE};
        \node[draw, dashed, rectangle, fill=none, fit=(proj)(cav2)(momentum), inner sep=0.6em] (feedback_chain) {};
        \node[below=0.2em of feedback_chain.south, align=center, font=\footnotesize, text width=0.75\columnwidth] {Independent variables as in standard EP};
        \draw[arrow] (F) -- node[left=0.2em, pos=0.5,rectangle, inner sep=0.2em, fill=white, fill opacity=0.95, text opacity=1.0]{\footnotesize $\hat{p}_\mathrm{LE}(\xv)$} (marg);
        \draw[arrow] (det) -- node[right=0.2em, pos=0.5,rectangle,inner sep=0.2em, fill=white, fill opacity=0.95,text opacity=1.0]{\footnotesize $\hat{P}_\mathrm{NLE}(\xv)$}(proj);

    \end{tikzpicture}

    \caption{Block diagram of the \ac{EP} framework, which iterates between a \acf{LE} and a \acf{NLE}. Estimators are colored in red, the projections onto factorized Gaussians are green, the factor divisions are blue, and the damping is gray. 
     }
    \label{fig:bcjrep_block_diagram}
\end{figure}

Existing methods address this limitation in different ways. Tree-EP retains pairwise dependencies on a tree \cite{minka_tree_ep,gta,wang_tree_ep}, while GEPNet uses a graph neural network within the NLE \cite{Kosasih22GnnMIMO}. Neural belief propagation (NBP) has also been studied for MIMO detection \cite{tan_neural_bp_mimo}. Liu and Li unfold BP and learn weights for interference estimation and message damping \cite{liu_neural_bp_mimo_forney}. Shirase et al. unfold Gaussian BP with trainable parameters for combining beliefs across iterations and scaling soft symbol estimates in correlated MIMO channels \cite{shirase_trainable_gabp}. These methods train BP detectors directly. Here, we construct pairwise factors from the joint Gaussian output of the EP linear estimator and NBP within the NLE, retaining the outer EP iterations. Other approaches, such as MEPD, learn parameters of the EP updates themselves \cite{mepd}.

{Inspired by GEPNet's graph-based NLE, we construct unary and pairwise factors from established Gaussian cavity calculations \cite{wang_tree_ep}. We compare a bivariate-cavity (BC) construction with a heuristic (Heu) construction, using NBP \cite{schmid22neuralBP} and covariance-based pruning \cite{zhou_pruning}. Scalar Gaussian feedback preserves the conventional LE interface.}

\acused{EP}\acused{LE}\acused{NLE}\acused{BP}\acused{NBP}
\section{System Model and Background}

\subsection{MIMO System Model}

We consider a complex-valued linear system of the form
\begin{equation*}
\tilde{\yv} = \tilde{\Hm} \tilde{\xv }+ \tilde{\nv},
\qquad \tilde{\nv}\sim \mathcal{C}\Nc(\boldsymbol{0}, \tilde{N}_0\Id)
\end{equation*}
where $\tilde{\nv}$ denotes circularly symmetric complex Gaussian noise and $\tilde{\xv}$ is the transmitted symbol vector drawn uniformly from a \ac{QAM} alphabet. 
The channel matrix $\tilde{\Hm}$ is assumed to be known at the receiver.

{The equivalent real-valued representation permits separate variance estimates for the in-phase and quadrature components and reduces the per-variable alphabet size for pairwise message passing.} We use
\begin{equation}
\yv = \Hm \xv +\nv \label{eq:real_system_model}
\end{equation}
with noise variance $N_0=\tilde N_0/2$ and
\begin{equation}\label{eq:decompose}
    \Hm = 
    \begin{bmatrix}
        \mathcal{R}(\tilde{\Hm}) & -\mathcal{I}(\tilde{\Hm}) \\
        \mathcal{I}(\tilde{\Hm}) & \mathcal{R}(\tilde{\Hm})
    \end{bmatrix}, \;
    \xv = [\mathcal{R}(\tilde{\xv})^\mathrm{T}, \mathcal{I}(\tilde{\xv})^\mathrm{T}]^\mathrm{T}
\end{equation}
Here, $\xv\in\mathcal X^K$ contains $K$ real components with PAM alphabet $\mathcal X$ and factorized prior $P(\xv)=\prod_{i=1}^{K}p(x_i)$.

\subsection{Expectation Propagation Detection}
Following Fig.~\ref{fig:bcjrep_block_diagram}, the \ac{LE} combines the likelihood $p(\yv|\xv)=\mathcal{N}(\yv:\Hm\xv,N_0\Id)$ with the Gaussian prior approximation $T_{\mathrm{A}}(\xv)=\prod_i t_{\mathrm{A}}(x_i)$, where $t_{\mathrm{A}}(x_i)=\mathcal{N}(x_i:m_{\mathrm{A},i},v_{\mathrm{A},i})$. With $\Vm_{\mathrm{A}}=\operatorname{diag}(v_{\mathrm{A},1},\ldots,v_{\mathrm{A},K})$, its output is $\hat{P}_{\mathrm{LE}}(\xv)=\mathcal{N}(\xv:\muv,\Sigmam)$, with
\begin{align}
    \Sigmam&=\left(\frac{1}{N_0}\Hm^{\mathrm{T}}\Hm+\Vm_{\mathrm{A}}^{-1}\right)^{-1},\label{eq:Sigma}\\
    \muv&=\Sigmam\left(\frac{1}{N_0}\Hm^{\mathrm{T}}\yv+\Vm_{\mathrm{A}}^{-1}\mv_{\mathrm{A}}\right).\label{eq:mu}
\end{align}
The subscript $\mathrm{A}$ denotes \emph{a priori} information supplied to the receiving estimator. Moment matching gives $Q(\xv)=\prod_i q(x_i)$, where $q(x_i)=\mathcal{N}(x_i:\mu_i,\sigma_i^2)$ and $\sigma_i^2=\Sigma_{i,i}$. Removing the incoming factor yields the scalar cavity
\begin{equation}
    q_{\mathrm{A}}(x_i)=\mathcal{N}(x_i:\mu_{\mathrm{A},i},\sigma^2_{\mathrm{A},i})
    \propto\frac{q(x_i)}{t_{\mathrm{A}}(x_i)},
\end{equation}
with parameters
\begin{align}\label{eq:ep-ufg-mu-sigma}
    \sigma^2_{\mathrm{A},i}&=\left(\frac{1}{\sigma_i^2}-\frac{1}{v_{\mathrm{A},i}}\right)^{-1},\nonumber\\
    \mu_{\mathrm{A},i}&=\sigma^2_{\mathrm{A},i}\left(\frac{\mu_i}{\sigma_i^2}-\frac{m_{\mathrm{A},i}}{v_{\mathrm{A},i}}\right).
\end{align}
We also denote this cavity by $q^{\backslash i}(x_i)$ and write $Q_{\mathrm{A}}(\xv)=\prod_i q_{\mathrm{A}}(x_i)$.
The conventional \ac{NLE} combines it with the uniform discrete symbol prior:
\begin{equation}
    \hat{p}_{\mathrm{NLE}}(x_i)\propto q_{\mathrm{A}}(x_i)p(x_i),
    \qquad x_i\in\mathcal{X},
\end{equation}
normalized over the real-valued symbol alphabet $\mathcal{X}$. The marginal means $m_i$ and variances $v_i$ define the factorized Gaussian projection and feedback factor
\begin{align}
    T(\xv)&=\prod_i\mathcal{N}(x_i:m_i,v_i),\label{eq:T_A}\\
    T'_{\mathrm{A}}(\xv)&\propto\frac{T(\xv)}{Q_{\mathrm{A}}(\xv)}.\label{eq:extrinsic}
\end{align}
The updated precisions and precision-weighted means are blended with their previous values using damping factor $\beta\in(0,1]$, yielding $T_{\mathrm{A}}$ for the next outer iteration $\ell$.

\subsection{Pairwise Factor Graphs and Belief Propagation}
We use the \acf{SPA}, a form of \ac{BP} \cite{kschischang01factorgraph}, to compute exact marginals on tree factor graphs and approximate marginals on loopy graphs. {Here, SPA implements the \ac{NLE} by approximating the symbol marginals of the joint model $\hat{P}_{\mathrm{NLE}}(\xv)\propto \widetilde{Q}_{\mathrm{A}}(\xv)\prod_i p(x_i)$, whose cavity information is represented by unary and pairwise factors}
\begin{equation}
    \log {\widetilde{Q}}_\mathrm{A}(\xv)=\sum_{(i,j)\in\mathcal{E}}\psi(x_i,x_j)+\sum_i\phi(x_i)+\text{const}.
\end{equation}
The factors $e^{\phi(x_i)}$ and $e^{\psi(x_i,x_j)}$ define a pairwise Markov random field, where $\phi$ and $\psi$ are their log-factors. For the observation model, this is the Ungerboeck factorization \cite{ungerboeck74observationmodel,colavolpe11ungerboeckdetection}. The edge set $\mathcal E$ contains each connected unordered pair once, and $\mathcal N(i)$ denotes the neighbors of $V_i$. The uniform prior is constant on $\mathcal X$ and omitted from the updates.

{The \ac{NLE} estimates the discrete symbol marginals of $\widetilde{Q}_{\mathrm A}(\xv)P(\xv)$:
\begin{equation}
    \hat{p}_{\mathrm{NLE}}(x_i)\approx\frac{1}{Z}
    \sum_{\xv_{\setminus i}\in\mathcal{X}^{K-1}}
    {\widetilde{Q}}_{\mathrm{A}}(\xv)P(\xv),\label{eq:NLE}
\end{equation}
where $\xv_{\setminus i}$ contains all symbols except $x_i$ and $Z$ normalizes the joint distribution.}

Starting with zero factor-to-variable log-messages, the updates are
\begin{equation}
    m_{V_i\rightarrow F_{i,j}}(x_i)=\phi(x_i)+\sum_{u\in\mathcal{N}(i)\setminus\{j\}}m_{F_{i,u}\rightarrow V_i}(x_i),
\end{equation}
\begin{equation}
    m_{F_{i,j}\rightarrow V_j}(x_j)=\operatorname{max}^{\star}_{x_i}\bigl(\psi(x_i,x_j)+m_{V_i\rightarrow F_{i,j}}(x_i)\bigr),
\end{equation}
where $F_{i,j}$ is a pairwise factor node and $\operatorname{max}^{\star}_{x_i}f(x_i)=\log\sum_{x_i\in\mathcal{X}}e^{f(x_i)}$ denotes log-sum-exp. After $N_{\mathrm{SPA}}$ iterations, the log-beliefs and normalized marginals are
\begin{align}
    b(x_i)&=\phi(x_i)+\sum_{u\in\mathcal{N}(i)}m_{F_{i,u}\rightarrow V_i}(x_i),\nonumber\\
    \hat{p}_{\mathrm{NLE}}(x_i)&=\frac{e^{b(x_i)}}{\sum_{a\in\mathcal{X}}e^{b(a)}}.
\end{align}
Their means and variances supply the Gaussian projection for the \ac{EP} feedback update.

Neural SPA uses trainable weights $w_0^{(k)},\ldots,w_3^{(k)}$ for the unary factors and message updates \cite{nachmani2016learning,schmid22neuralBP}:
\begin{align}
 m_{V_i\to F_{i,j}}^{(k)}(x_i)
 &=w_0^{(k)}\phi(x_i)
   +w_1^{(k)}\!\sum_{u\in\mathcal N(i)\setminus\{j\}}
   m_{F_{i,u}\to V_i}^{(k-1)}(x_i),\nonumber\\
 m_{F_{i,j}\to V_j}^{(k)}(x_j)
 &=\operatorname{max}^{\star}_{x_i}\Bigl(
   w_2^{(k)} m_{V_i\to F_{i,j}}^{(k)}(x_i)\nonumber\\
 &\hspace{25mm}+w_3^{(k)}\psi(x_i,x_j)\Bigr).
\end{align}
Updates run on the retained edge set $\mathcal E$, with weights shared across edges. Unit weights recover SPA on this graph. Log-messages reset to zero each outer iteration.

\subsection{Pairwise Graph Pruning}
{Inspired by the directional pruning in \cite{zhou_pruning}, we use symmetric, undirected edge pruning in the projection after the LE. For each channel draw and outer EP iteration, the current LMMSE covariance $\Sigmam$ gives:
\begin{equation}
 r_{i,j}=\frac{\Sigma_{i,j}^2}{\Sigma_{i,i}\Sigma_{j,j}},\qquad
 \bar r_i=\frac{1}{K-1}\sum_{j\ne i}r_{i,j}.
\end{equation}
An undirected edge $\{i,j\}$ is selected when
\begin{equation}
 \frac{r_{i,j}+r_{j,i}}{2}\geq\alpha\frac{\bar r_i+\bar r_j}{2},
\end{equation}
with $i\ne j$ and $\alpha\geq0$.
 Pair cavities need only be calculated for selected edges and only these adges are considered in the edge set $\mathcal E$ of the factor graph. 
  Thus, fewer pairwise cavity distributions pass from LE to NLE, and $\mathcal N(i)$ contains only retained neighbors.
   The edge set $\mathcal E$ is recomputed each outer iteration and fixed during NBP.}

\section{Pairwise NLE Construction}
{We construct the unary and pairwise log-factors used by the \ac{NLE} from the Gaussian output of the \ac{LE}. The BC construction uses bivariate Gaussian cavities \cite{minka_tree_ep,wang_tree_ep}, while a heuristic alternative inspired by \cite{Kosasih22GnnMIMO} combines scalar cavity information with off-diagonal precision entries.}

The superscript BC denotes the bivariate-cavity construction, whereas Heu denotes the heuristic construction. The detectors are EP--NBP (BC) and EP--NBP (Heu), with NBP implemented by neural \ac{SPA}. These superscripts also identify $\widetilde Q_{\mathrm A}$ and $\psi$. The log-factor weights $\mathcal W_\phi$ and $\mathcal W_\psi$ are learned offline and fixed during detection; cavity parameters and $\mathcal E$ change between outer iterations.

{The constructed ${\widetilde{Q}}_{\mathrm A}$ is used only inside the NLE. Feedback to the \ac{LE} removes only the scalar cavities coming into the \ac{NLE}
\begin{equation}
T'_{\mathrm A}(\xv)\propto\prod_i\frac{\mathcal N(x_i:m_i,v_i)}{q_{\mathrm A}(x_i)}.
\end{equation}
Writing site precision and information as $\tau_i$ and $\nu_i$, respectively, gives
\begin{align}
\tau_i'&=v_i^{-1}-\sigma_{\mathrm A,i}^{-2},\qquad
\nu_i'=m_i/v_i-\mu_{\mathrm A,i}/\sigma_{\mathrm A,i}^{2},\nonumber\\
(\tau_i,\nu_i)^{(\ell+1)}&=(1-\beta)(\tau_i,\nu_i)^{(\ell)}+\beta(\tau_i',\nu_i').
\end{align}}

\subsection{Unary Factor Construction}\label{sec:selfpotential}
All constructions use the unary log-factor derived from the scalar cavity in \eqref{eq:ep-ufg-mu-sigma}, with trainable weights:
\begin{equation}\label{eq:unary_potential}
\phi_{\mathcal{W}_\phi}(x_i) = \frac{w_{\phi,1}}{\sigma^2_{\mathrm{A},i}} \left(\mu_{\mathrm{A},i} x_i-\frac{w_{\phi,2}}{2}x_i^2\right) + \text{const}.
\end{equation}
The weight $w_{\phi,1}$ scales the complete log-factor, while $w_{\phi,2}$ adjusts its quadratic term relative to the linear term. Setting both to one recovers the scalar cavity log-density up to an additive constant.
If one would use constant pairwise log-factors then the conventional symbol-wise \ac{EP} update would be recovered.

\subsection{Bivariate Gaussian Cavity Construction}\label{sec:pair}
We first recall the bivariate Gaussian cavity calculation from the tree-based approach in \cite{minka_tree_ep,wang_tree_ep}. 
In contrast, we do not restrict the pairwise factors to a tree, but retain (potentially) all pairwise factors. 
Consequently, the resulting factor graph is loopy and a suitable \ac{NLE} must be used, here \ac{NBP}.
The \ac{LE} provides bivariate marginals $q(x_i,x_j)=\mathcal{N}([x_i,x_j]^{\mathrm{T}}:\muv_{i,j},\Sigmam_{i,j})$ with
\begin{align*}
\muv_{i,j} =& \begin{bmatrix} \mu_i \\ \mu_j \end{bmatrix}, \quad \Sigmam_{i,j}=\begin{bmatrix} \sigma^2_{i}& \Sigma_{i,j} \\ \Sigma_{j,i}& \sigma^2_{j} \end{bmatrix}.  \end{align*}
The bivariate Gaussian cavity (pair cavity) is obtained by dividing each bivariate marginal by the incoming scalar Gaussian factors of its two variables. This gives
\begin{align*}
q^{\backslash i,j}(x_i,x_j) \propto &\; \frac{q(x_i,x_j)}{t_{\mathrm{A}}(x_i)t_{\mathrm{A}}(x_j)}\\
\Sigmam_{\mathrm{A},i,j} =&  \Big(\Sigmam^{-1}_{i,j} - \begin{bmatrix} v_{\mathrm{A},i}^{-1} & 0 \\ 0 & v_{\mathrm{A},j}^{-1} \end{bmatrix}\Big)^{-1}\\
\muv_{\mathrm{A},i,j} = & \Sigmam_{\mathrm{A},i,j}\Big( \Sigmam^{-1}_{i,j} \muv_{i,j} - \begin{bmatrix} m_{\mathrm{A},i}/v_{\mathrm{A},i} \\ m_{\mathrm{A},j}/v_{\mathrm{A},j} \end{bmatrix}\Big)
\end{align*}
When its precision is positive definite, the normalized cavity is Gaussian with the above covariance and mean.
Non-positive definite pairwise cavities did not occur in our experiments, but if they do, one can simply omit it the corresponding pairwise factor.

Combining these cavities with the scalar cavities gives the unweighted global approximation \cite{minka_tree_ep} used in the \ac{NLE}
\begin{equation}\label{eq:global}
{\widetilde{Q}}^\mathrm{BC}_\mathrm{A}(\xv) = \prod_{(i,j)\in \mathcal{E}} \underbrace{\frac{ q^{\backslash i,j}(x_i,x_j)}{ q^{\backslash i}(x_i) q^{\backslash j}(x_j)}}_{e^{\psi^{\mathrm{BC}}(x_i, x_j)}}
\prod_{i=1}^{K} \underbrace{q^{\backslash i}(x_i) \vphantom{\frac{ q^{\backslash i,j}(x_i,x_j)}{ q^{\backslash i}(x_i) q^{\backslash i}(x_j)}}}_{e^{\phi(x_i)}} 
\end{equation}
The pairwise log-factor $\psi^{\mathrm{BC}}$ removes the scalar cavity contributions from each pair. We introduce trainable weights as
\begin{align}\label{eq:weighted_pair_factor}
\psi^{\mathrm{BC}}_{\mathcal W_\psi}(x_i,x_j)
&=w_{\psi,1}\bigl[\log q^{\backslash i,j}(x_i,x_j)\nonumber\\
&\quad-w_{\psi,2}\bigl(\log q^{\backslash i}(x_i)
+\log q^{\backslash j}(x_j)\bigr)\bigr].
\end{align}
Here, $w_{\psi,1}$ scales the complete log-factor, while $w_{\psi,2}$ adjusts the scalar-cavity normalization. Unit weights recover the unweighted construction.

\begin{figure*}[t]
    \centering
    \input{results}
    \caption{Detection results for $32\times32$ MIMO with 16-QAM: (a) SER versus SNR for independent Rayleigh fading; dashed~\linestyleicon{dashed} and solid~\linestyleicon{solid} curves denote one and three outer EP iterations, respectively (except LAMA), and dotted~\linestyleicon{dotted} curves show the untrained single-iteration BC variant. {Each outer EP iteration includes two SPA rounds for EP--NBP. LAMA uses 100 iterations in (a).} (b) SER versus SNR for the correlated TDL-B channel with three outer EP iterations or up to 100 LAMA iterations. (c) SER versus {online operations} (excluding preprocessing and training) at 21\,dB. Colors and markers identify the same detectors across all panels.}
    \label{fig:results}
    \vspace{-1em}
\end{figure*}
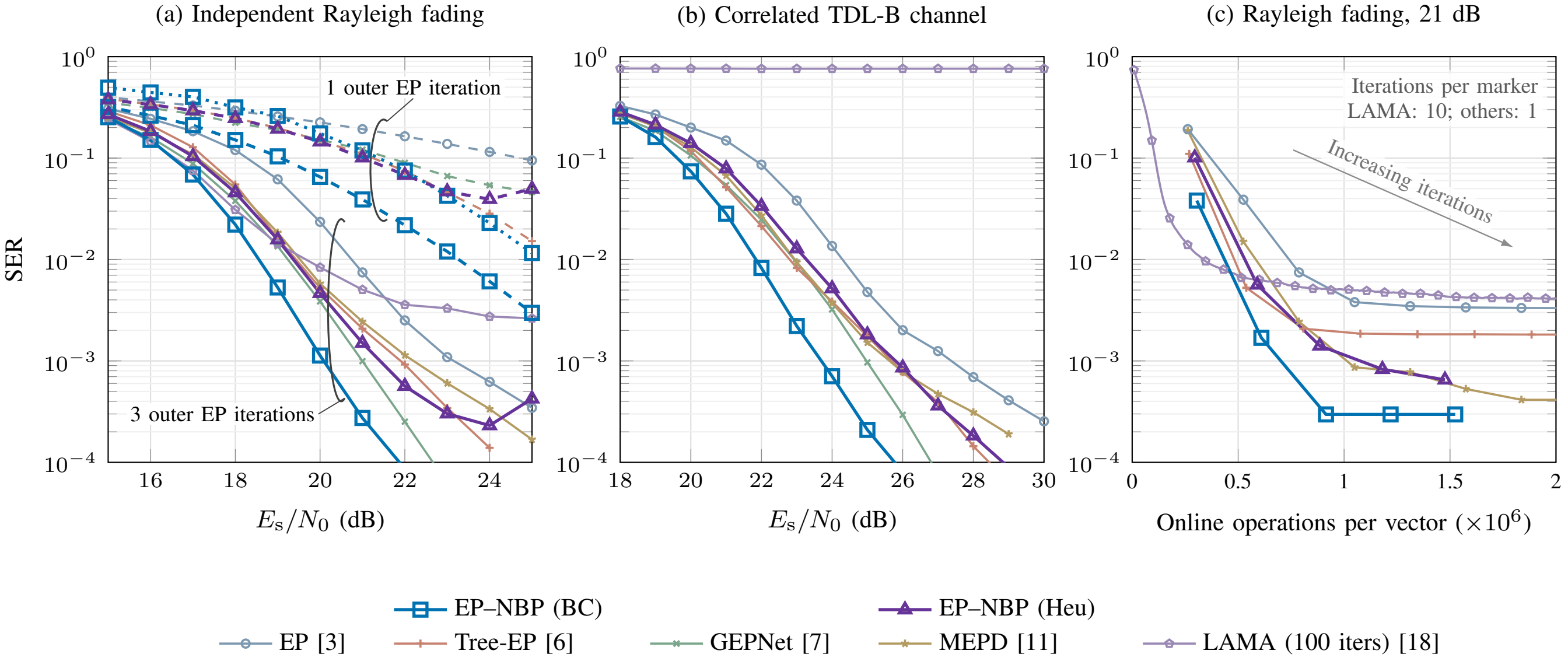

\subsection{Heuristic Construction}\label{sec:heuristic}
The heuristic construction, inspired by \cite{Kosasih22GnnMIMO}, combines scalar cavity information from conventional \ac{EP} with off-diagonal precision entries from the joint \ac{LE} output to define a reference precision $\Lambdam_{\mathrm{Heu}}$. We retain the scalar cavity precisions on the diagonal and use the \ac{LE} precision matrix to specify pairwise interactions:
\begin{equation}
    [\Lambdam_{\mathrm{Heu}}]_{i,j}=
    \begin{cases}
        1/\sigma^2_{\mathrm{A},i}, & i=j,\\
        [\Sigmam^{-1}]_{i,j}, & i\neq j.
    \end{cases}
\end{equation}
If $\Lambdam_{\mathrm{Heu}}$ is positive definite, which was always the case in our experiments, it defines ${\widetilde{Q}}^{\mathrm{Heu}}_{\mathrm{A}}(\xv)=\mathcal{N}(\xv:\muv_{\mathrm{A}},\Lambdam_{\mathrm{Heu}}^{-1})$, which generally is not a cavity distribution, since the  prior to the \ac{LE} is not removed from the off diagonal entries.
 We define the trainable pairwise log-factor as
\begin{equation}\label{eq:ep-ufg-psi}
\begin{aligned}
\psi^{\mathrm{Heu}}_{\mathcal{W}_\psi}(x_i,x_j)
 &=w_{\psi,1}[\Lambdam_{\mathrm{Heu}}]_{i,j}\bigl(\mu_{\mathrm{A},j}x_i\nobreak\\
 &\qquad+\mu_{\mathrm{A},i}x_j-w_{\psi,2}x_ix_j\bigr).
\end{aligned}
\end{equation}
The trainable weight $w_{\psi,1}$ scales the complete pairwise log-factor, while $w_{\psi,2}$ adjusts the cross term relative to the linear terms.

Like GEPNet, this construction augments scalar cavity information with non-cavity off-diagonal dependence information from the \ac{LE}.

\section{Numerical Results}

\subsection{Simulation and Training Setup}\label{sec:simulation_setup}
We consider a $32\times32$ single-user \ac{MIMO} system with 16-\ac{QAM} and perfect \ac{CSI} at the receiver. We evaluate both \ac{i.i.d.} Rayleigh fading and the center subcarrier of the 3GPP TDL-B100 channel profile (100\,ns RMS delay spread). The latter uses exponential spatial correlation coefficients of $0.3$ at the transmitter and $0.6$ at the receiver. The learned detectors are trained using Adam with batch size 64, learning rate $10^{-3}$, and $60{,}000$ updates. Training resumes from the best checkpoint every $15{,}000$ updates.
We train the weights using symbol cross-entropy computed from the normalized beliefs $\hat p_{\mathrm{NLE}}(x_i)$ after the final outer EP and inner SPA iterations.
 Training covers \ac{SNR} values uniformly in the range 16 to 26\,dB for the \ac{i.i.d.} Rayleigh channel and the range 18 to 28\,dB for the correlated TDL-B channel. The \ac{EP} damping factor is fixed at $\beta=0.1$. The \ac{SPA}-based detectors use $N_{\mathrm{SPA}}=2$ inner iterations, and pruning is incorporated during training with $\alpha=2$ (removing $82\%$ to $92\%$ of candidate edges, with an average of $84\%$). 

{For the $32\times32$ complex system, the number of real-valued variables is $K=64$. The scalar sites are initialized with zero mean and unit variance and negative site precisions are retained in $T'_\mathrm{A}(\xv)$ as in \cite{mepd}.
Before moment calculation, symbol log-metrics are shifted by their maximum and clipped to $[-15,0]$.}

\subsection{Isolating the NLE: Single EP Iteration}
{Figure~\ref{fig:results}(a) compares one and three outer EP iterations, each including two inner SPA iterations for EP--NBP.
 With the stated Gaussian initialization, the first conventional EP linear estimate is the LMMSE estimate. The BC curves outperform LMMSE at higher SNR even without training, supporting the usefulness of pairwise information. Training provides further gains. The heuristic construction Heu yields smaller improvements, indicating that bivariate messages are beneficial compared to just retaining off-diagonal covariances.
 Also it shows an error floor at high SNR, because one set of weights is used for all SNRs. The BC construction shows no error floor, suggesting that the bivariate cavity construction is more robust to SNR variation.}

\subsection{Iterative EP Detection}
After three outer iterations in Fig.~\ref{fig:results}(a), EP--NBP (Heu) and GEPNet still perform similarly, suggesting that neural \ac{SPA} can largely match a \ac{GNN}-based \ac{NLE} within their related frameworks. EP--NBP (BC) performs better, supporting the benefit of using bivariate Gaussian cavities. MEPD \cite{mepd} instead learns three weights in the scalar \ac{EP} updates and Tree-EP follows Algorithm~3 in \cite{wang_tree_ep}.

{The correlated single-subcarrier experiment in Fig.~\ref{fig:results}(b) supports the benefit of the bivariate-cavity construction in a second channel setting. 
 }

LAMA exhibits error-floor behavior at high \ac{SNR} in Fig.~\ref{fig:results}(a), qualitatively consistent with the finite-dimensional results in \cite[Fig.~6(b)]{jeon2018lama}. Even after 100 iterations, it remains above the proposed detectors at high \ac{SNR}.

\subsection{Performance--Complexity Tradeoff}
{Figure~\ref{fig:results}(c) reports the number of online operations. Online operations here count the iterative detection steps after preprocessing, excluding the computations like $\Hm^{\mathsf T}\Hm$, as well as offline training.
 GEPNet exceeds the computational range shown on the horizontal axis and is therefore omitted. The accompanying accounting retains dominant arithmetic terms after channel setup and observation projection and uses a fixed retained-edge fraction of $0.16$ after pruning. 
For $M=|\mathcal X|$ and $D$ retained undirected edges, SPA work scales as $O(N_{\mathrm{SPA}}DM^2)$, with $2N_{\mathrm{SPA}}DM$ log-sum-exp reductions over $M$ inputs. Dense LE updates, pruning, pair-factor construction, and moments add approximately $O(K^3)$, $O(K^2)$, $O(DM^2)$, and $O(KM)$ per outer iteration. }

\section{Conclusion}
We presented unary and pairwise factor constructions that turn Gaussian cavity information into a \ac{NBP}-based \ac{NLE} within the conventional \ac{EP} loop. In the evaluated MIMO setting, EP--NBP (Heu) achieves performance similar to GEPNet, suggesting that neural \ac{SPA} can suffice for nonlinear estimation without a \ac{GNN}. EP--NBP (BC) improves detection further, including after a single outer iteration, supporting the importance of factor construction. Its gains within the evaluated iteration budgets and sparse message passing yield a favorable performance--complexity tradeoff.

\input{main.bbl}
\end{document}

%% file: results.tex
\begin{tikzpicture}
\definecolor{resultBC}{HTML}{0072B2}
\definecolor{resultHeu}{HTML}{663399}
\definecolor{resultEP}{HTML}{7D99B1}
\definecolor{resultTreeEP}{HTML}{C78370}
\definecolor{resultGEPNet}{HTML}{7BA68B}
\definecolor{resultMEPD}{HTML}{B39B62}
\definecolor{resultLAMA}{HTML}{9B89B5}

\begin{groupplot}[
    group style={group size=3 by 1,horizontal sep=1.0cm},
    scale only axis,
    width=0.265\textwidth,height=4.6cm,
    ymode=log,ymin=1e-4,ymax=1,
    ylabel={SER},
    grid=both,minor grid style={gray!12},major grid style={gray!25},
    tick label style={font=\scriptsize},label style={font=\footnotesize},
    title style={font=\footnotesize},
    every axis plot/.append style={mark size=1.5pt,line width=0.7pt,mark options={solid,fill=none}},
    legend columns=5,
    legend style={font=\footnotesize,draw=none,/tikz/every even column/.append style={column sep=1.3em}},
    legend cell align=left,
]
\nextgroupplot[title={(a) Independent Rayleigh fading},legend to name=resultsSharedLegend,
    xlabel={$E_{\mathrm s}/N_0$ (dB)},xmin=15,xmax=25,xtick distance=2]

\addlegendimage{empty legend}
\addlegendentry{}
\addlegendimage{mark size=2.1pt,line width=1.0pt,mark options={solid,fill=none},resultBC,mark=square,solid}
\addlegendentry{EP--NBP (BC)}
\addlegendimage{empty legend}
\addlegendentry{}
\addlegendimage{mark size=2.1pt,line width=1.0pt,mark options={solid,fill=none},resultHeu,mark=triangle,solid}
\addlegendentry{EP--NBP (Heu)}
\addlegendimage{empty legend}
\addlegendentry{}
\addlegendimage{mark size=1.3pt,mark options={solid,fill=none},resultEP,mark=o,solid}
\addlegendentry{EP~\cite{ep_cespedes}}
\addlegendimage{mark size=1.3pt,mark options={solid,fill=none},resultTreeEP,mark=+,solid}
\addlegendentry{Tree-EP~\cite{wang_tree_ep}}
\addlegendimage{mark size=1.3pt,mark options={solid,fill=none},resultGEPNet,mark=x,solid}
\addlegendentry{GEPNet~\cite{Kosasih22GnnMIMO}}
\addlegendimage{mark size=1.3pt,mark options={solid,fill=none},resultMEPD,mark=star,solid}
\addlegendentry{MEPD~\cite{mepd}}
\addlegendimage{mark size=1.3pt,mark options={solid,fill=none},resultLAMA,mark=pentagon,solid}
\addlegendentry{LAMA (100 iters)~\cite{jeon2018lama}}
\addplot[mark size=1.3pt,resultEP,mark=o,dashed,forget plot] table[x=snr,y=ser_1,col sep=comma] {data/rayleigh_ep.csv};
\addplot[mark size=1.3pt,resultEP,mark=o,solid,forget plot] table[x=snr,y=ser_3,col sep=comma] {data/rayleigh_ep.csv};
\addplot[mark size=1.3pt,resultTreeEP,mark=+,dashed,forget plot] table[x=snr,y=ser,col sep=comma] {data/rayleigh_treeep_single.csv};
\addplot[mark size=1.3pt,resultTreeEP,mark=+,solid,forget plot] table[x=snr,y=ser,col sep=comma] {data/rayleigh_treeep_iterative.csv};
\addplot[mark size=1.3pt,resultGEPNet,mark=x,dashed,forget plot] table[x=snr,y=ser,col sep=comma] {data/rayleigh_gepnet_single.csv};
\addplot[mark size=1.3pt,resultGEPNet,mark=x,solid,forget plot] table[x=snr,y=ser,col sep=comma] {data/rayleigh_gepnet_iterative.csv};
\addplot[mark size=1.3pt,resultMEPD,mark=star,solid,forget plot] table[x=snr,y=ser,col sep=comma] {data/rayleigh_mepd_iterative.csv};
\addplot[mark size=1.3pt,resultLAMA,mark=pentagon,solid,forget plot] table[x=snr,y=ser,col sep=comma] {data/rayleigh_lama.csv};
\addplot[mark size=2.1pt,line width=1.0pt,resultBC,mark=square,dashed,forget plot] table[x=snr,y=ser,col sep=comma] {data/rayleigh_bc_single.csv};
\addplot[mark size=2.1pt,line width=1.0pt,resultBC,mark=square,dotted,forget plot] table[x=snr,y=ser,col sep=comma] {data/rayleigh_bc_untrained.csv};
\addplot[mark size=2.1pt,line width=1.0pt,resultBC,mark=square,solid,forget plot] table[x=snr,y=ser,col sep=comma] {data/rayleigh_bc_iterative.csv};
\addplot[mark size=2.1pt,line width=1.0pt,resultHeu,mark=triangle,dashed,forget plot] table[x=snr,y=ser,col sep=comma] {data/rayleigh_heu_single.csv};
\addplot[mark size=2.1pt,line width=1.0pt,resultHeu,mark=triangle,solid,forget plot] table[x=snr,y=ser,col sep=comma] {data/rayleigh_heu_iterative.csv};
\begin{scope}[shift={(axis cs:20.5,0.0031622777)},x=1cm,y=1cm]
    \draw[black!75,line width=0.6pt]
        (0.03882286,0.99744496) arc[start angle=75,end angle=285,x radius=0.15cm,y radius=1.03263101cm];
    \coordinate (iterativeGuide) at (0.03882286,-0.99744496);
\end{scope}
\begin{scope}[shift={(axis cs:21.5,0.0758946638)},x=1cm,y=1cm]
    \draw[black!75,line width=0.6pt]
        (0.03882286,0.55540735) arc[start angle=75,end angle=285,x radius=0.15cm,y radius=0.57500000cm];
    \coordinate (nonIterativeGuide) at (0.03882286,0.55540735);
\end{scope}
\node[font=\scriptsize,fill=white,inner sep=1pt]
    (iterativeLabel) at (axis cs:17.7,0.0003) {\textcolor{black}{3 outer EP iterations}};
\draw[black!75,line width=0.35pt] (iterativeLabel.east) -- (iterativeGuide);
\node[font=\scriptsize,fill=white,inner sep=1pt]
    (nonIterativeLabel) at (axis cs:22.2,0.5) {\textcolor{black}{1 outer EP iteration}};
\draw[black!75,line width=0.35pt] (nonIterativeLabel.south) -- (nonIterativeGuide);
\nextgroupplot[title={(b) Correlated TDL-B channel},ylabel={},
    xlabel={$E_{\mathrm s}/N_0$ (dB)},xmin=18,xmax=30,xtick distance=2]

\addplot[mark size=1.3pt,resultEP,mark=o,solid,forget plot] table[x=snr,y=ser,col sep=comma] {data/tdl_ep.csv};
\addplot[mark size=1.3pt,resultLAMA,mark=pentagon,solid,forget plot] table[x=snr,y=ser,col sep=comma] {data/tdl_lama.csv};
\addplot[mark size=1.3pt,resultGEPNet,mark=x,solid,forget plot] table[x=snr,y=ser,col sep=comma] {data/tdl_gepnet.csv};
\addplot[mark size=1.3pt,resultTreeEP,mark=+,solid,forget plot] table[x=esn0_db,y=ser,col sep=comma] {data/tdl_treeep.csv};
\addplot[mark size=1.3pt,resultMEPD,mark=star,solid,forget plot] table[x=snr,y=ser,col sep=comma] {data/tdl_mepd.csv};
\addplot[mark size=2.1pt,line width=1.0pt,resultBC,mark=square,solid,forget plot] table[x=snr,y=ser,col sep=comma] {data/tdl_bc.csv};
\addplot[mark size=2.1pt,line width=1.0pt,resultHeu,mark=triangle,solid,forget plot] table[x=snr,y=ser,col sep=comma] {data/tdl_heu.csv};
\nextgroupplot[title={(c) Rayleigh fading, 21 dB},ylabel={},
    xlabel={Online operations per vector ($\times10^6$)},
    xmin=0,xmax=2e6,scaled x ticks=false,
    xtick={0,0.5e6,1e6,1.5e6,2e6},xticklabels={0,0.5,1,1.5,2}]

\addplot[mark size=1.3pt,resultMEPD,mark=star,solid,forget plot] table[x=complexity,y=ser,col sep=comma] {data/complexity_mepd.csv};
\addplot[mark size=1.3pt,resultEP,mark=o,solid,forget plot] table[x=complexity,y=ser,col sep=comma] {data/complexity_ep.csv};
\addplot[mark size=1.3pt,resultTreeEP,mark=+,solid,forget plot] table[x=complexity,y=ser,col sep=comma] {data/complexity_treeep.csv};
\addplot[mark size=1.3pt,resultLAMA,mark=pentagon,mark repeat=10,mark phase=1,solid,forget plot] table[x=complexity,y=ser,col sep=comma] {data/complexity_lama.csv};
\addplot[mark size=2.1pt,line width=1.0pt,resultBC,mark=square,solid,forget plot] table[x=complexity,y=ser,col sep=comma] {data/complexity_bc.csv};
\addplot[mark size=2.1pt,line width=1.0pt,resultHeu,mark=triangle,solid,forget plot] table[x=complexity,y=ser,col sep=comma] {data/complexity_heu.csv};
\node[anchor=north east,font=\scriptsize,text=black!65,align=right,
    fill=white,fill opacity=0.85,text opacity=1,inner sep=1.5pt]
    at (rel axis cs:0.97,0.96) {Iterations per marker\\LAMA: 10; others: 1};
\draw[-{Latex[length=1.4mm,width=0.9mm]},draw=black!45,line width=0.45pt]
    (rel axis cs:0.38,0.77) --
    node[midway,above=1pt,sloped,font=\scriptsize,text=black!55,
        fill=white,fill opacity=0.8,text opacity=1,inner sep=1pt]
        {Increasing iterations}
    (rel axis cs:0.90,0.53);
\end{groupplot}
\node[anchor=north,inner sep=0pt] at
    ([yshift=-1.4cm]$(group c1r1.south west)!0.5!(group c3r1.south east)$)
    {\pgfplotslegendfromname{resultsSharedLegend}};
\end{tikzpicture}